\documentclass[aps,prc ,twocolumn, nofootinbib,superscriptaddress]{revtex4-2}

\usepackage{graphicx} % Required for inserting images
\usepackage{amsmath,amssymb,bm}
\usepackage{hyperref}
\usepackage{ulem}
\usepackage[dvipsnames,usenames]{xcolor}

\DeclareRobustCommand{\OPE}{\ensuremath{\mathrm{OPE}}}
\DeclareRobustCommand{\TPE}{\ensuremath{\mathrm{TPE}}}

\DeclareRobustCommand{\Tlab}{\ensuremath{T_{\mathrm{lab}}}}

\DeclareRobustCommand{\data}{\ensuremath{D}}
\DeclareRobustCommand{\model}{\ensuremath{M}}

\begin{document}

\title{Bayesian Comparison of Competing Power Countings in the ${}^3P_0$ NN Channel}
\author{Evan Combes}
\affiliation{Department of Physics and Astronomy, University of
  Tennessee, Knoxville, TN 37996, USA}

\author{Sanket Sharma}
\affiliation{Department of Physics and Astronomy, University of
  Tennessee, Knoxville, TN 37996, USA} 
  
  \author{Lucas Platter}
\affiliation{Department of Physics and Astronomy, University of
  Tennessee, Knoxville, TN 37996, USA} \affiliation{Physics Division,
  Oak Ridge National Laboratory, Oak Ridge, TN 37831, USA}

\begin{abstract}
    Using Bayesian model selection techniques, we compare the Weinberg and Long-Yang power counting schemes
    that are used to create the ordering for the nuclear Hamiltonian derived from chiral effective theory. We focus on the uncoupled ${}^3P_0$ neutron-proton scattering channel where these ordering schemes lead to different prescriptions. We compute cross sections up to $\mathcal{O}(Q^3)$ in each power counting by first computing phase shifts and fitting contact parameters across several lab energies. The quantified model evidence in favor of each power counting scheme is determined under the two metrics of predictive power and naturalness of convergence of observable predictions. Cutoff dependence is marginalized over and a variety of cutoff windows are employed for the analysis. 
    We find that across three priors on the size of EFT truncation errors selected in this work, the Weinberg power counting is almost always favored, with exceptions under one prior when high energy points are introduced into the analysis.
\end{abstract}

\maketitle

\section{Introduction}
\label{sec:introduction}
A critical tool in the arsenal of nuclear theory is effective field theories (EFTs), which enable a systematically improvable description of observables in nuclear systems. EFTs at a base level are low-energy expansions of a full theory, and it is therefore standard to order an EFT in terms of an expansion parameter $Q$. The expansion parameter is defined in terms of a ratio of natural scales; in chiral EFT, for example, a typical choice is of the form $Q = \frac{q}{\Lambda_\chi}$, where $q$ is some natural momentum in the desired context, and $\Lambda_\chi$ is the chiral EFT breakdown scale. However, how to order an EFT in terms of powers of the expansion parameter, the power counting of the EFT, is not always clear cut. Going in tandem with that lack of clarity, within chiral EFT, there is an ongoing debate around cutoff dependence in EFT observable calculations~\cite{Epelbaum2009, vankolck2020}. 

In chiral EFT, the most frequently used power counting scheme is by far the Weinberg power counting (WC) scheme~\cite{Weinberg:1990rz}. For all of its use however, the WC contains a UV cutoff, and consequently, there remains a cutoff dependence order-by-order in the EFT observable predictions. Importantly, that dependence is not generally guaranteed to be absorbable by the available low energy constants (LECs) at a given order under the WC~\cite{Nogga2005}. Thus, it is seen that the aforementioned debate on the topic of cutoff dependence in EFT observable predictions is tied to the EFT power counting. 

While all sides of the debate agree that observables should have minimal cutoff dependence, as large as the first omitted order, there is disagreement in particular about the cutoff range that should be explored when testing for cutoff dependence. In a renormalization group invariant theory, the cutoff can be made arbitrarily large. However, there is concern that bringing the cutoff above the EFT breakdown scale comes with negative consequences, such as unintentionally introducing short-range effects. In that way, the large points of disagreement can be framed as the overarching question of how EFT observable predictions vary with cutoff variation. With those considerations, two schools of thought have formed around the topic of cutoff dependence in chiral EFT. 

The first school is the school of Epelbaum and collaborators that argue that a smooth, regulator-independent $\Lambda \to \infty$ limit at every finite order is not a necessary or generally attainable EFT requirement~\cite{gasparyan2022, Gasparyan:2022mcl, Gasparyan_2023, Epelbaum_2015, Epelbaum2015, Reinert2018}. Chiral EFT is then treated as a finite-resolution theory, where a cutoff is chosen near the breakdown scale, $\Lambda \sim \Lambda_\chi$, and an interaction is constructed whose cutoff artifacts are controlled within that region. In their view, pushing the cutoff far above the breakdown scale can expose regulator artifacts and short-distance structure outside the EFT's intended domain. It is contended that finite-cutoff renormalization can still absorb the relevant cutoff-enhanced contributions into the available LECs, so that residual cutoff dependence does not introduce terms of the size of the truncation error~\cite{Gasparyan:2022mcl}. Thus, so long as EFT predictions do not vary greatly with cutoff variation, the explicit cutoff dependence is argued not to pose a fundamental problem~\cite{Gasparyan:2022mcl, Epelbaum_2015}.

In contrast, there is the school of thought initiated by Nogga and collaborators~\cite{Nogga2005}, and picked up by Long and Yang and collaborators, in which order-by-order renormalization group invariance is treated as the defining consistency test of a power counting scheme~\cite{LongYang2011, vankolck2020}. Since the cutoff is nonphysical, they require that, after the LECs assigned at a given order are refitted, all cutoff dependence larger than the expected truncation error be absorbed by the finite set of counterterms assigned at that order~\cite{Nogga2005, Birse_2006, Long_2012}. That applies even as the cutoff is raised well above low-energy scales. To achieve the latter, counterterms can be promoted from higher order in the WC to lower order~\cite{Birse_2006}. Those requirements are defining features of the Long-Yang power counting (LYC) scheme, in which counterterms are promoted relative to the WC when necessary to renormalize the nonperturbative leading order amplitude, while subleading corrections are generally treated perturbatively~\cite{LongYang2011}.

Over the years, several additional power counting schemes have been proposed
for chiral EFT in the two-nucleon sector. Kaplan, Savage, and
Wise~\cite{Kaplan1998} proposed a power counting in which pion exchange is treated perturbatively. The convergence radius of this
expansion in spin-triplet channels was investigated in     Refs.~\cite{Fleming2000,Kaplan2020} and it was found that it was found that this counting was limited to momenta below the pion mass scale. Birse~\cite{Birse_2006} used the Wilsonian renormalization group to derive a power counting for short-range interactions that assigns fractional powers of
the expansion parameter $Q$ to certain operators. Pav\'on Valderrama~\cite{PavonValderrama2011} investigated the renormalization of perturbative two-pion exchange in the presence of nonperturbative one-pion exchange. More recently, Peng, Lyu, and Long~\cite{Peng2020} explored an alternative perturbative treatment focusing on the ${}^3P_0$ channel.
Here, we will restrict our comparison to the Weinberg and Long-Yang power counting schemes. 

In this paper, we will not attempt to directly settle the aforementioned debates. Rather, in this work we aim to take robust steps towards producing a comprehensive framework for complete comparisons of EFT power counting schemes. In that pursuit, we turn to Bayesian analytical techniques, which have long been used in numerous other fields for the purpose of informing model selection. Following the pioneering work of Schindler and Phillips~\cite{Schindler:2008fh}, Bayesian analytical techniques have been used in nuclear EFTs to determine posteriors for low-energy constants~\cite{Wesolowski_2019}, analyze the truncation errors of nuclear EFTs~\cite{Furnstahl_2015, Melendez2017}, and also to infer their breakdown scales~\cite{Ekstrom:2024dqr,Ekstrom:2025ost}. In our first steps, we will here construct a narrowly tailored comparison of the WC and LYC.

For our comparison, we will lock on to the ${}^3P_0$ neutron-proton scattering channel, where the tensor component of one-pion exchange is attractive and singular at short distances. Given that property, the ${}^3P_0$ channel has been examined under both power counting schemes in plentiful publications~\cite{LongYang2011, gasparyan2022}. The observable of interest in the comparison will be the ${}^3P_0$ neutron-proton scattering cross sections, with each model prediction carried out through $\mathcal{O}(Q^3)$. The scattering phase shifts, and thus the cross sections, are obtained by numerically solving the regulated Lippmann–Schwinger equation for the scattering amplitude. LECs are fitted to phase shift predictions drawn from the Nijmegen-1 potential~\cite{Stoks1994}, which was constructed using the Nijmegen 1993 nucleon–nucleon partial-wave analysis~\cite{Stoks_1993}. To weigh the model evidence for each power counting, two metrics are used: the predictive power of the power counting and the naturalness of order-by-order convergence of EFT predictions. In that way, the evidence for each model is said to be \textit{convergence-informed}. This comparison evaluates model evidence over selected energies and cutoff ranges; it does not by itself establish or refute the formal large-cutoff renormalizability of either scheme.

This paper is ordered as follows: first, we provide brief descriptions of the WC and LYC schemes and their respective contributions at orders up to $\mathcal{O}(Q^3)$; second, we discuss the phase shift calculations and the fitting of LECs to Nijmegen-1 phase shift data using the prescription laid out by Thim, Ekstr\"{o}m, and Forss\'{e}n~\cite{ThimNnMwpc}; next, we detail both Bayesian inference in the framing of the BUQEYE collaboration~\cite{Furnstahl_2015} and the basis of Bayesian model selection; lastly, we describe the quantification of the convergence-informed model evidence and present results.

\section{Weinberg and Long-Yang Power Counting Schemes}
\label{sec:powercounting}
The WC scheme is very well known and has been used extensively since its inception by Weinberg~\cite{Weinberg:1990rz, WEINBERG19913}. At its core, the WC is an answer to the problem of nuclear physics' inherently non-perturbative nature. That nature implies that a nuclear physics scattering process should correspond to an infinite set of Feynman diagrams; to overcome that problem, Weinberg applied a power counting expansion to the nuclear potential using naive dimensional analysis. That truncated potential is then inserted directly into the Lippmann-Schwinger equation, thus providing an avenue for handling non-perturbative physics. 

While highly successful phenomenologically, as mentioned earlier, the WC does not possess renormalization group invariance. Consequently, iterating over the truncated nuclear potential can introduce short distance sensitivity, such as from the singular component of the one pion exchange potential. In some partial waves, that sensitivity is not necessarily absorbed by the contact operators the WC assigns at a given order. In turn, contact terms at a given order may be unable to properly absorb divergences in loop integrals, leaving an explicit dependence on the cutoff scale. However, it has been argued by Epelbaum and Gasparyan~\cite{Gasparyan:2022mcl, gasparyan2022} that this is not inherently a problem. As EFTs will begin to capture short-range physics at energies beyond their high-energy cutoff scales, it is considered not to be appropriate anyway to take the cutoff above the EFT breakdown scale. Thus, so long as EFT predictions do not vary greatly with cutoff variation, the explicit cutoff dependence is argued not to pose a problem~\cite{Gasparyan:2022mcl, Epelbaum_2015}.

The LYC scheme is an answer to the WC scheme's property of not being renormalization group invariant. By strictly demanding renormalization group invariance at every order, the LYC is able to do away with the cutoff dependence encountered in WC by promoting higher-derivative contact terms to lower orders in the power counting~\cite{LongYang2011}. Those promotions ensure that relevant contact terms are available at a given order to absorb cutoff dependence. In the views of Long and Yang and of van Kolck~\cite{vankolck2020}, the freedom from cutoff dependence is freedom from a nonphysical computational device. It is argued that if an observable changes strongly as the cutoff is raised after all LECs assigned at that order have been refit, then short-distance physics is leaking into the result. That is seen to signal a missing counterterm at that order or an incorrect assignment of its size~\cite{vankolck2020, LongYang2011, Nogga2005}.

The leading order of the WC was first written down by Weinberg in his seminal papers on nucleon-nucleon scattering \cite{Weinberg:1990rz, WEINBERG19913}. The next-to-leading order $\mathcal{O}(Q^2)$ in this counting was first considered by Ord{\'o}{\~n}ez and van Kolck in Refs.~\cite{Ordonez_1994,Ordonez_1996} and was later brought into energy-independent form by Epelbaum, Gl\"ockle and Mei\ss ner \cite{Epelbaoum_1998}. The energy independent expression for the next-to-next-to-leading order $\mathcal{O}(Q^3)$ was then derived shortly after and published in Ref.~\cite{EPELBAUM2000295}.

Turning our attention explicitly to the ${}^3P_0$ channel, in the WC the ${}^3P_0$ contact is absent at $\mathcal{O}(Q^0)$ and first appears at $\mathcal{O}(Q^2)$. The $\mathcal{O}(Q^1)$ potential contribution vanishes in the standard Weinberg sequence, so that the phase shifts and cross sections at up to $\mathcal{O}(Q^1)$ are identical to their $\mathcal{O}(Q^0)$ results. Up to $\mathcal{O}(Q^3)$, where each order is given cumulatively, the Weinberg power counting is
\begin{align}
  Q^0 &: V^{(0)}_{\OPE}~,\\
  Q^1 &: Q^0~,\\
  Q^2 &: V^{(0)}_{\OPE}+V_{\TPE}^{(2)}+C^{(2)}_{{}^3P_0}\,p'p~,\\
  Q^3 &: V^{(0)}_{\OPE}+V_{\TPE}^{(2)}+V_{\TPE}^{(3)}
            +C^{(3)}_{{}^3P_0}\,p'p~.
\end{align}
Above, OPE and TPE stand for one- and two-pion exchange, respectively. Superscripts on potentials denote the order at which they first enter, while superscripts on contacts denote the contact calibrated at that order. 

On the other hand, in the LYC, only the $\mathcal{O}(Q^0)$ interaction is iterated nonperturbatively, while higher-power corrections are evaluated in distorted-wave perturbation theory. The schematic structure in ${}^3P_0$, where each order is given individually rather than cumulatively, is
\begin{align}
  Q^0 &: V^{(0)}_{\OPE}+D_{{}^3P_0}^{(0)}\,p'p~,\\
  Q^1 &: 0~,\\
  Q^2 &: V^{(2)}_{\text{TPE}}
      +D_{{}^3P_0}^{(1)}\,p'p
      +E_{{}^3P_0}^{(0)}\,p'p(p'^2+p^2)~, \\
    Q^3 &: V^{(3)}_{\text{TPE}} + D_{{}^3P_0}^{(2)}\,p'p
      +E_{{}^3P_0}^{(1)}\,p'p(p'^2+p^2) ~.
\end{align}
Above, superscripts on potentials denote the order at which they first enter, while superscripts on contact parameters denote successive perturbative corrections to those parameters. To distinguish the two power countings, $C$ is used for the WC contacts while $D$ and $E$ are used for the different contact structures in the LYC.

\section{Phase Shift Calculations}\label{sec:phase-shifts}
Though the central observable to be compared in this analysis is the np-scattering uncoupled ${}^3 P_0$ cross section, we will take a detour and first calculate the phase shifts and from those the partial-wave cross sections. The cross sections are then obtained through the standard uncoupled $J=0$ partial-wave cross section equation,
\begin{equation}
    \sigma (T_{\text{lab}}, \Lambda) = \frac{4\pi}{p_0^2} \sin^2 \left( \delta (T_{\text{lab}}, \Lambda) \right)~,
\end{equation}
where $p_0$ is the on-shell momentum in the center-of-mass frame. 

For the WC calculations, we use the semilocal momentum-space (SMS) chiral potential of Reinert, Krebs, and Epelbaum~\cite{Reinert2018}, and solve the K-matrix Lippmann-Schwinger equation through an iterated K-matrix approach. Numerically, we use Gauss-Legendre quadrature with 45 points and set an integration cutoff $\Lambda_{\rm{LS}} = 7000~\rm{MeV}$; we note that $\Lambda_{\rm{LS}}$ is not the regulator cutoff $\Lambda$. The singular on-shell momentum point is treated using principal value subtraction. Once the on-shell scalar K-matrix $K_{\text{on}}(T_{\text{lab}})$ has been determined, the phase shift can be identified through the relation
\begin{align}
    \delta(T_{\text{lab}}) &= -\tan^{-1}\left( \pi \mu p_0 K_{\text{on}}(T_{\text{lab}}) \right)~,
\end{align}
where $\mu$ is the reduced mass of the system. For the lab energies, multiple sets are used. The base set contains the lab energies $T_{\text{lab}} \in \{ 5, 20, 40, 70, 90, 125\}$; from there, the analysis is performed again with the lab energies $T_{\rm{lab}} = 150, 175, 200$ MeV successively added to the set. In this way, the impact of somewhat-high lab energies on the model evidence can be determined. Those sets of lab energies are utilized in the calculations for both power counting schemes. 

For the LYC calculations, we use distorted-wave Born approximation techniques. Thus in contrast to the WC, only the leading order interaction is iterated nonperturbatively, while all higher order interactions are treated perturbatively. The leading order T-matrix is obtained from solving the T-matrix Lippmann-Schwinger equation using the same quadrature and number of grid points as used in the WC phase shift calculations; however, the momentum-space cutoff is taken as $\Lambda + 1500$, where $\Lambda$ is the EFT cutoff. For the Long-Yang potentials, nonperturbative leading order T-matrix, distorted-wave Born approximations at higher orders, momentum and angular quadratures, and phase shifts, we used the publicly available code from O. Thim~\cite{ThimNnMwpc}. 

At the end of the day, both the Weinberg and Long-Yang phase shifts still have unfitted contact interaction parameters. Generically, we write a phase shift up to order $n$ as
\begin{equation}
    \delta^{(n)} = \delta_0 + \delta_1 + ... + \delta_n ~,
\end{equation}
where subscripts denote phase shift contributions arising from a given order. For the fitting we follow the prescription of Thim, Ekstr\"{o}m, and Forss\'{e}n~\cite{Ekstrom:2024}. Under that prescription, the contacts are fit order-by-order at increasing lab energies such that fits at each order are preserved. We find that this approach, compared to performing a global fit, provides a more transparent and reproducible analysis. As well, it avoids the final comparison between the power counting schemes becoming a contest of which one was met with a better global fit. 

Beginning with the Long-Yang fitting, first the $\mathcal{O}(Q^0)$ phase shift is set equal to the corresponding Nijmegen phase shift at lab energy $T_{\text{lab}} = 25$~MeV:
\begin{equation}
    \delta_{\text{LY}}^{(0)}\left(D_{{}^3P_0}^{(0)}; 25~\text{MeV} \right) = \delta_{\text{Nijm}}(25~\text{MeV})~.
\end{equation}
At $\mathcal{O}(Q^2)$ there are two contacts to fit. The first fit equation is chosen to preserve the 25 MeV $\mathcal{O}(Q^0)$ calibration, so that
\begin{equation}
    \delta^{\text{LY}}_{2}\left(D_{{}^3P_0}^{(1)}; E_{{}^3P_0}^{(0)}; 25~\text{MeV} \right) = 0 ~.
\end{equation}
The second fit equation then fits the $\mathcal{O}(Q^2)$ contacts at 50 MeV:
\begin{equation}
     \delta_{\text{LY}}^{\left( 0  \right)}(50~\text{MeV}) +  \delta^{\text{LY}}_{2}(50~\text{MeV}) = \delta_{\text{Nijm}}(50~\text{MeV})~.
\end{equation}
For clarity, the $\mathcal{O}(Q^0)$ contacts are not refit at 50 MeV. Then finally at $\mathcal{O}(Q^3)$, again with two contacts, the choice is made to fit at two lab energies:
\begin{align}
    \delta_{\text{LY}}^{(3)}\left(D_{{}^3P_0}^{(2)}; E_{{}^3P_0}^{(1)};75~\text{MeV} \right) &= \delta_{\text{Nijm}}(75~\text{MeV}) ~, \\
    \delta_{\text{LY}}^{(3)}\left(D_{{}^3P_0}^{(2)}; E_{{}^3P_0}^{(1)}; 100~\text{MeV} \right) &= \delta_{\text{Nijm}}(100~\text{MeV}) ~.
\end{align}

For the Weinberg phase shifts, there is no contact to fit at $\mathcal{O}(Q^0)$. At up to $\mathcal{O}(Q^2)$, the contact is fitted at $T_{\text{lab}} = 50$ MeV:
\begin{equation}
    \delta_{\text{W}}^{(2)}\left(C^{(2)}_{{}^3P_0}; 50~\text{MeV} \right) = \delta_{\text{Nijm}}(50~\text{MeV})~.
\end{equation}
As there is only one contact parameter in the Weinberg counting at $\mathcal{O}(Q^3)$, we instead make a joint compromise for the Weinberg $Q^3$ phase shift fit:
\begin{align}
    C^{(3)}_{{}^3P_0} &= \text{argmin}\left[ \left(\delta_{\text{W}}^{(3)}(75~\text{MeV}) - \delta_{\text{Nijm}}(75~\text{MeV}) \right)^2 \right.\nonumber \\
    &\hspace{0.3cm} \left. + \left(\delta_{\text{W}}^{(3)}(100~\text{MeV}) - \delta_{\text{Nijm}}(100~\text{MeV}) \right)^2 \right] ~.
\end{align}
To avoid phase shift predictions becoming simple fits to data, the lab energies at which the contacts are fitted are explicitly omitted in the final analysis. As the nuclear potential depends on the cutoff scale, the contacts are refitted at every cutoff. Given there is no requirement to fit the LECs using the calibration energies above, we explore some alternative selections in Appendix~\ref{sec:phase-shift-appendix}.

\section{EFT Predictions and Truncation Errors}
A generic $n$-th order EFT prediction for a given observable can be expressed order-by-order in the expansion parameter $Q$ as~\cite{Furnstahl_2015}
\begin{equation}
    X^{(n)}(k) = X_{\text{ref}}(k) \sum_{i=0}^n c_i(k) Q^i (k)~.
\end{equation}
Above, $X_{\text{ref}}$ denotes the natural scale for the observable; a typical choice of natural scale is the leading order prediction for the observable, though other choices are well-motivated. For a natural order-by-order convergence, the coefficients $c_i(k)$ are expected to be $\mathcal{O}(1)$. In that framing, the truncation error at order $n$ is then
\begin{equation}
    \Delta_n(k) = X_{\text{ref}}(k)\sum_{j = n+1}^\infty c_j (k) Q^j (k)~.
\end{equation}
Consequently, truncation errors can be used to estimate the coefficients $c_i(k)$ after scaling by the expected expansion parameter. In comparing the WC and LYC, the expansion parameter is
\begin{equation}\label{eq:expansionparam}
    Q(k) = \frac{\text{max}(k, m_\pi)}{\Lambda_\chi}~,
\end{equation}
where $m_\pi$ is the pion mass and $\Lambda_\chi = 600$ MeV. The use of $\text{max}(k, m_\pi)$ is chosen to reflect the fact that the pion mass is one of the low-energy scales in chiral effective theory. It also serves the practical purpose of keeping truncation errors from becoming arbitrarily small. 

If the total truncation error is dominated by the leading truncation error, then 
\begin{equation}\label{eq:truncerror}
    \Delta_n(k) \approx X_{\text{ref}}(k) c_{n+1} (k) Q^{n+1} (k)~.
\end{equation}
That formulation can be used as a benchmark for the naturalness of the order-by-order convergence of the two power countings. That is, the difference between the observable calculated up to order $n$ and order $n-1$ is
\begin{equation}
    X^{(n)}(k) - X^{(n-1)}(k) = X_{\text{ref}}(k) c_{n} (k) Q^{n} (k)~.
\end{equation}
In practice, that difference can be used to determine if the order-by-order difference scales appropriately with $Q(k)$. Alternatively, it can be used to check the naturalness of coefficients by rewriting as
\begin{equation}\label{eq:eftcoeffs}
    c_n(k) = \frac{X^{(n)}(k) - X^{(n-1)}(k)}{X_{\text{ref}}(k) Q^n(k)}~.
\end{equation}
Then, for example, $c_3(k)$ would measure the naturalness of convergence of EFT observables going from final order $Q^2$ to $Q^3$. A more credible power counting should give coefficients that are of natural size, reasonably smooth in energy, and not systematically growing with order. For that reason, the coefficients $c_n$ as determined by Eq.~\ref{eq:eftcoeffs} will be called \textit{naturalness coefficients}.

\section{Bayesian Model Selection}
Bayesian statistical techniques provide many avenues for quantifying the relative degree of belief in predictions made by two or more models. Indeed, Bayesian model selection can be used to compare complete probabilistic models and not just their fits to data. To this end, the factor which quantifies the relative degree of belief is the Bayes factor, which is also called the evidence ratio. For a set of data $\data$ and models $\model_1$ and $\model_2$, the Bayes factor is defined as the ratio of the likelihood probabilities of the two models:

\begin{equation}\label{eq:bf-unmarg}
    B_{M_1/M_2} = \frac{P(\data | \model_1, I)}{P(\data | \model_2, I)} ~,
\end{equation}
where $I$ is the set of background assumptions that are made in determining the likelihoods. Going forward, it should be assumed that all likelihood probabilities are implicitly conditioned on such background assumptions. In practice, the log-Bayes factor,
\begin{equation}
    \log\left( B_{M_1/M_2} \right) = \left( \frac{P(\data | \model_1, I)}{P(\data | \model_2, I)} \right) ~,
\end{equation}
is often preferred so that positive and negative log-Bayes factors favor models $\model_1$ and $\model_2$, respectively. As the model likelihoods reflect evidence in support of the models, we will often refer to them as "model evidence" or simply "evidence". The formulation of a quantity comparing the strength of evidences of two models is not new, and has roots going back nearly 100 years~\cite{jeffreys1935some}. In recent times, the Bayes factor has been used to quantify strength of evidence in a number of physics applications, such as identifying more favored equation of state models for neutron stars~\cite{imamneutroneos2025}, comparing relativistic heavy-ion collision models~\cite{Jahan_2026}, and comparing dark matter models describing the rotation curve of the Milky Way~\cite{Singh_2026}.

Strictly speaking, Eq.~\eqref{eq:bf-unmarg} assumes the models have no model parameters. Of course, more often than not, each model will have its own set of model parameters. Depending on the intended analysis, those parameters may be of no interest and serve only as nuisance parameters. The process of integrating out unwanted parameters is called marginalization. For some continuous model parameter $\theta$, the model likelihood marginalized over $\theta$ is
\begin{equation}
    Z(\data | \model) = \int d\theta P(\data | \model, \theta) P(\theta | \model) ~,
\end{equation}
where $P(\theta | \model)$ is the prior distribution for $\theta$ for the given model $M$. The integral thus weights the likelihood over the prior distribution of the model parameter $\theta$. In turn, prior beliefs about marginalized parameters can greatly impact the model evidence. $Z$ will be used throughout this work to indicate marginalized likelihoods.

As we aim to compare the WC and LYC across cutoff scales, the cutoff scales thus serve as nuisance parameters to be marginalized over. In terms of marginalized likelihoods $Z(\data | \model)$, the Bayes factor is rewritten as
\begin{equation}
    B_{M_1/M_2} = \frac{Z(\data | \model_1)}{Z(\data | \model_2)} ~.
\end{equation}
In this work, we will marginalize over EFT cutoffs within a variety of selected cutoff windows. The Bayes factor will thus be a function of the upper cutoff-window boundary $\Lambda_{\text{max}}$. We use discrete increments for the cutoff window and uniform weightings for each cutoff, so that the discrete marginalized model likelihood is:
\begin{equation}
    Z(\data | \model, \mathcal{W}) = \frac{1}{N_{\mathcal{W}}}\sum_{\Lambda}^{\Lambda_{\text{max}}} P(\data | \model, \Lambda)~,
\end{equation}
where $N_{\mathcal{W}}$ is the number of discrete cutoff values in the cutoff window $\mathcal{W}$ with maximum cutoff $\Lambda_{\text{max}}$. In this work the initial cutoff window is composed of just a single value, $\Lambda = 400$ MeV, with each subsequent window adding an additional cutoff in increments of 25 MeV up to a maximum of 800 MeV. 

When marginalizing over some model parameter, there is also the possibility that the model evidence is weakened through that marginalization. That is, a flexible model may be able to produce an excellent maximum likelihood, but if that only pertains to a small part of its allowed parameter space, then its average likelihood—and therefore its evidence—is reduced. That penalty in evidence is called the Occam penalty. To understand Occam penalties in this context, consider that rather than compare evidence marginalized over a cutoff window, one could instead compare the best performance of each power counting within that window. That is, we could define a best-evidence likelihood,
\begin{equation}
    L_M^{\max}(\mathcal{W}) = \max_{\Lambda\in \mathcal{W}} P(D| \model, \Lambda)~,
\end{equation}
and then compare those. Note that the best evidence for each model will not necessarily occur at the same cutoff. Under that framing, the Occam penalty is the ratio of the marginalized evidence to the best evidence,
\begin{equation}
    O_M(\mathcal{W}) = \frac{Z(\data | \model, \mathcal{W})}{L_M^{\max}(\mathcal{W})}~,
\end{equation}
so that the marginalized evidence is therefore the product of the best performance factor and the Occam penalty:
\begin{equation}
    Z(\data | \model) = L_M^{\max}(\mathcal{W}) O_M(\mathcal{W}) ~.
\end{equation}
It is then clear how the Occam penalty acts to reduce the evidence in favor of a model, relative to its best performance. In terms of log-evidence, the positive-valued negative log-penalty is the difference between the log-best evidence and log-marginalized evidence,
\begin{equation}
    -\log(O_M(\mathcal{W})) = \log \left( L_M^{\max}(\mathcal{W}) \right) - \log\left( Z(\data | \model) \right) ~, 
\end{equation}
which is what we will explicitly quantify. 

With those considerations, the log-Bayes factor can also then be rewritten in terms of the best evidences and Occam penalties, with arguments suppressed:
\begin{align}
 \log \left( B_{\rm LY/W} \right)
 &= \log \left( \frac{Z_{\rm LY}}{Z_{\rm W}} \right) \nonumber \\
 &= \log \left(\frac{L_{\rm LY}^{\max}}{L_{\rm W}^{\max}} \right)
   - \log \left( \frac{O_{\rm W}}{O_{\rm LY}} \right) ~.
 \label{eq:cutoff-penalty-decomposition}
\end{align}
With that decomposition, the second term above determines how far the cutoff marginalization shifts the comparison away from the best-evidence comparison. As noted, Occam penalties arise in principle as a negative consequence of a model's flexibility. However, a small penalty alone is not evidence of good predictions: a model that predicts equally poorly at every cutoff also has zero penalty. The Occam penalty should therefore be understood as quantifying the part of the model comparison that can be attributed to cutoff marginalization. As well, it is explicitly not an additional penalty for the number of contact operators.

Aside from cutoff marginalization, any other model inputs or parameters would also have corresponding Occam penalties. However, we will not explore those further and will only provide discussion of the cutoff-marginalization Occam penalty. For that reason, "Occam penalty" should hereafter be understood to refer specifically to the cutoff-marginalization Occam penalty.

In using the general EFT approach for the treatment of observables, a number of pitfalls may be encountered. For instance, in Eq.~\ref{eq:eftcoeffs}, if the size of observable predictions varies greatly between orders, then the naturalness coefficients can become of unnatural size if the reference scale of the observable is not chosen appropriately. This highlights a more general difficulty: making static choices for various parameters that don't reflect the true size of those parameters at every order. To overcome such difficulties, the choice is made here to use a convergence-informed approach in determining the power countings' model evidences, rather than make static assumptions about the sizes of the reference scale or naturalness coefficients. 

\section{Convergence-Informed Model Evidence}\label{sec:convergence_informed}
In this work, the model likelihoods are chosen to be Gaussian distributions that are independent at each lab energy. For the distribution standard deviations, we use the generalized form of EFT truncation errors shown in Eq.~\eqref{eq:truncerror}, so that the likelihoods reflect convergence naturalness. The distribution standard deviations are thus of the form
\begin{equation}\label{eq:cross_section_error}
  \sigma_{\mathrm{err}}(\Tlab, \Lambda) = \bar{c} \,
  Q(\Tlab)^{\eta_{\mathrm{omit}}}\,
  \sigma_{\rm ref}(\Tlab, \Lambda) ~,
\end{equation}
where $\eta_{\text{omit}}$ is the first omitted power of the expansion parameter, $\sigma_{\rm ref}$ is the reference scale, and $\bar{c}$ is standing in for the associated leading truncation error coefficient $c_4$; $c_4$ is not quantified here, and so we have used the notation $\bar{c}$ to avoid confusion. Given that $c_4$ is not quantified, $\bar{c}$ will instead be marginalized over, and three ways of assigning a prior to $\bar{c}$ will be explored. $\sigma_{\rm ref}$ is chosen to be the maximum value between the final-order model prediction and a floor value $\sigma_{\rm ref, floor} = 0.05 ~\rm{mb}$,
\begin{equation}\label{eq:sigmaref}
    \sigma_{\rm ref}(T_{\rm lab}, \Lambda) = \text{max}\left( \left| \sigma_{\rm model}(T_{\rm lab}, \Lambda) \right|, \sigma_{\rm ref, floor} \right)~.
\end{equation}
The final-order model prediction, rather than the leading-order model prediction, is chosen to avoid a potentially strong bias in favor of one or another model, in the case that one model's order-by-order corrections are considerably unnatural.

\begin{figure*}[t]
    \includegraphics[scale=0.55]{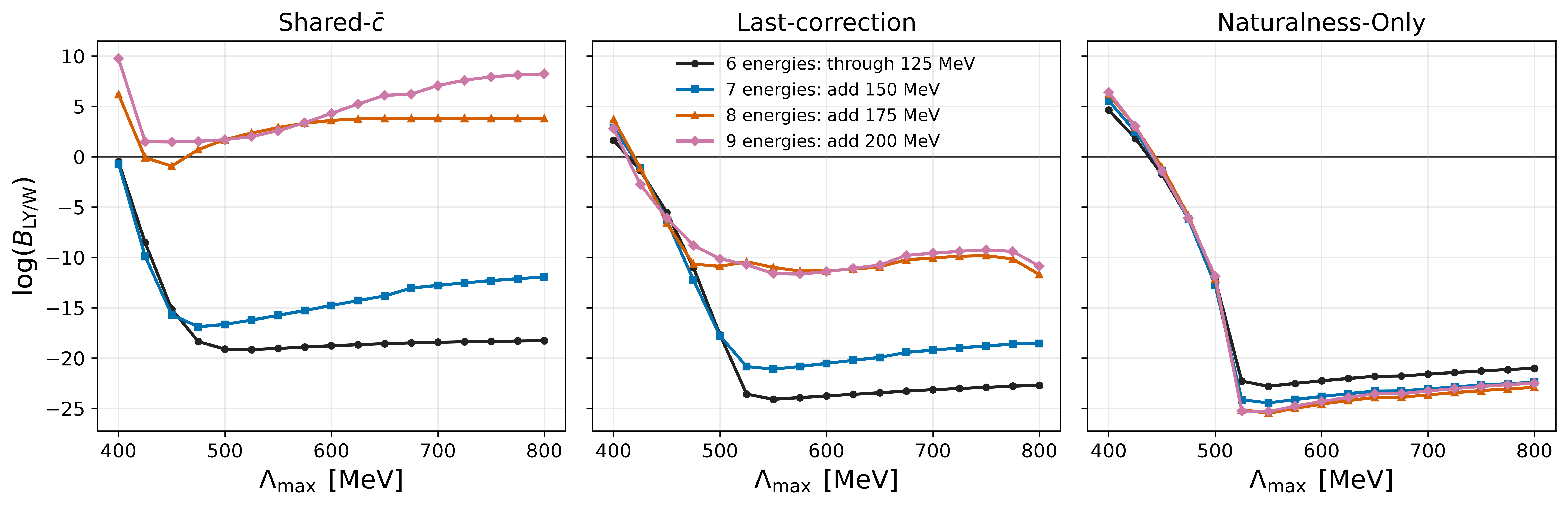}
    \caption{The log-Bayes factors $\log \left( B_{\rm{LY/W}} \right)$ representing the strength of evidence in support of the Weinberg and Long-Yang power counting schemes at a number of cutoff windows. Positive values support the Long-Yang power counting over the Weinberg power counting. $\Lambda_{\rm{max}}$ is the upper-cutoff boundary for each window. log-Bayes factors are displayed for the shared-$\bar{c}$, last-correction, and naturalness-only approaches used to assign a prior to $\bar{c}$. The log-Bayes factors are calculated using the set of lab energies $T_{\rm{lab}} = \{ 5, 20, 40, 70, 90, 125 \}$ MeV and the sets that successively add 150, 175, and 200 MeV points.}
    \label{fig:bayesfactor}
\end{figure*}
For distribution means, the Nijmegen-1 cross sections, calculated from the Nijmegen-1 phase shifts, are chosen. In that way, the likelihoods reflect the predictive power of the EFT observable predictions. Then the non-marginalized model evidence for model $M$, at an assumed order in the expansion parameter, is
\begin{equation}\label{eq:evidence}
     P (D| M, \bar{c}, \Lambda) = \prod_j \mathcal{N}\left(\sigma_{M, j}(\Lambda) - \sigma_{\text{Nijm},j} ; \sigma^2_{\text{err},j}(\Lambda, \bar{c}) \right)~,
\end{equation}
where $j$ is indexing the lab energies and where $\sigma_{\text{Nijm},j}$ is the Nijmegen-1 cross section at lab energy $j$. Thus, the log-Bayes factor, with positive values favoring LYC and negatives values favoring WC, is expressed as
\begin{equation}
    \log\left( B_{\rm{LY/W}} \right) = \log\left( \frac{P (D| \rm{LY}, \Lambda, \bar{c})}{P (D| \rm{W}, \Lambda, \bar{c})} \right)~.
\end{equation}

As mentioned, $\bar{c}$ will here be marginalized over with a selection of three priors. Two of those priors will be informed by the sizes of the naturalness coefficients at each lab energy, and hence are convergence-informed. In reference to Eq.~\ref{eq:eftcoeffs}, the naturalness coefficient between orders $n$ and $n-1$ is 
\begin{equation}
    c_n(k, \Lambda) = \frac{\sigma^{(n)}(k, \Lambda) - \sigma^{(n-1)}(k, \Lambda)}{\sigma_{\text{ref}}(k, \Lambda) Q^n(k)}~,
\end{equation}
where $\sigma_{\text{ref}}$ should be understood to be the reference cross section for final order $n$. Treating the set of coefficients $\{c_{n, i}\}$ as belonging to a Gaussian distribution with unknown standard deviation $\bar{c}$, the convergence likelihood is then
\begin{equation}\label{eq:coeffs_likelihood}
    P(c_{n, i}| \bar{c}, \Lambda) = \prod_i \frac{1}{\sqrt{2\pi} \bar{c}} \exp\left(  - \frac{c_{n,i}^2(\Lambda)}{2\bar{c}^2}\right) ~.
\end{equation}
Note that the set of lab energies indexed $j$ in Eq.~\ref{eq:evidence} is not required to be the set used to inform the $\bar{c}$ distribution, and hence the index $i$ is used here instead. As $\bar{c}$ is necessarily positive-definite, it is safer to work in terms of its log, $x = \log(\bar{c})$. Correspondingly, $x$ is given a prior distribution $P(x) = \mathcal{N}(0, \log(2)^2)$ and Eq.~\ref{eq:coeffs_likelihood} is rewritten as
\begin{equation}
    P(c_{n, i}| x, \Lambda) = \prod_i \frac{1}{\sqrt{2\pi} e^x} \exp\left(  - \frac{c_{n,i}^2(\Lambda)}{2 e^{2x}}\right) ~.
\end{equation}
An alternative choice is a scaled inverse-$\chi^2$ prior on $\bar{c}$, as used for example in Ref.~\cite{Melendez2019} which allows for 
analytic marginalization. Here, we use a log-normal prior to encode our expectation of natural sized expansion coefficients.

In turn, through Bayes' theorem, the normalized posterior distribution for $x$ is 
\begin{equation}
    P(x| c_{n,i}, \Lambda) = \frac{P(c_{n,i}| x, \Lambda)P(x)}{\int dx^\prime P(c_{n,i}|x^\prime, \Lambda )P(x^\prime)} ~.
\end{equation}
Then weighting the model evidence according to the posterior of $x$, the model evidence $P(D| M, \bar{c}, \Lambda)$, Eq.~\ref{eq:evidence}, is marginalized as:
\begin{equation}
    Z(D |\model, c_{n,j}, \Lambda)  = \int dx P (D|\model, x, \Lambda) P(x | c_{n,j}, \Lambda) ~.
\end{equation}
It is worth noting how the convergence history alone informs the distribution $P(x| c_{n,i}, \Lambda)$. In that way, this method does not fit $\bar{c}$ to the Nijmegen results. Instead, this method creates a paradigm in which an unnaturally large order-by-order correction does not independently penalize a model; rather, the penalty emerges as a broader predictive uncertainty, which in turns leads to weaker model evidence. 

Within the convergence-informed approach detailed so far, a \textit{shared}-$\bar{c}$ assumption is made that each naturalness coefficient in the set $\{c_{n,i}\}$ belongs to a Gaussian distribution of the same standard deviation. Thus, calculated corrections up to some order inform the size of the coefficients at the next order. Of course, there are alternative assumptions that could be made. Given the impact of prior beliefs in a Bayesian analysis context, we will examine two additional means of assigning a prior to $\bar{c}$ in order to provide a more complete comparison of the power countings. 

One alternative approach is a \textit{last-correction} approach that treats each set of naturalness coefficients as belonging to a Gaussian distribution with a unique standard deviation. In that way, only the corrections between the next-to-final order and final order calculations, rather than every order, would inform the $\bar{c}$ distribution. For example, the set of naturalness coefficients $\{ c_{3,i} \}$ would follow the shared distribution
\begin{equation}
    P(c_{3, i}| \bar{c}_3, \Lambda) = \prod_i \frac{1}{\sqrt{2\pi} \bar{c}_3} \exp\left(  - \frac{c_{3,i}^2(\Lambda)}{2\bar{c}_3^2}\right) ~,
\end{equation}
where $\bar{c}_3$ is the unique standard deviation for that set. That alternative could be preferable in some situations, such as for preventing one model from being unfairly punished in the Bayes factor if the shared-$\bar{c}$ assumption leads a substantial number of its order corrections to fall outside the predicted interval. 

Yet another approach would be a \textit{naturalness-only} approach that does not utilize the order-by-order corrections at all. Instead, one could take $\bar{c}$ as being unknown and simply marginalize over it using the prior $P(x) = \mathcal{N}(0, \log(2)^2)$. This is a more agnostic approach, which chooses to minimize the use of prior information. 

As the use of Bayesian statistical techniques inherently does not select a most appropriate prior distribution, the resultant model evidence from each choice of prior on $\bar{c}$ will be presented and compared. As with the cutoff marginalization and LEC fitting, there is an associated Occam penalty generated by marginalizing over $\bar{c}$ rather than selecting a value that individually yields the best performance. The same as the Occam penalties arising from the fitting of LECs, the Occam penalty from $\bar{c}$-marginalization will not be explicitly quantified in order to keep the presented analysis focused.

\begin{figure*}
     \includegraphics[scale=0.55]{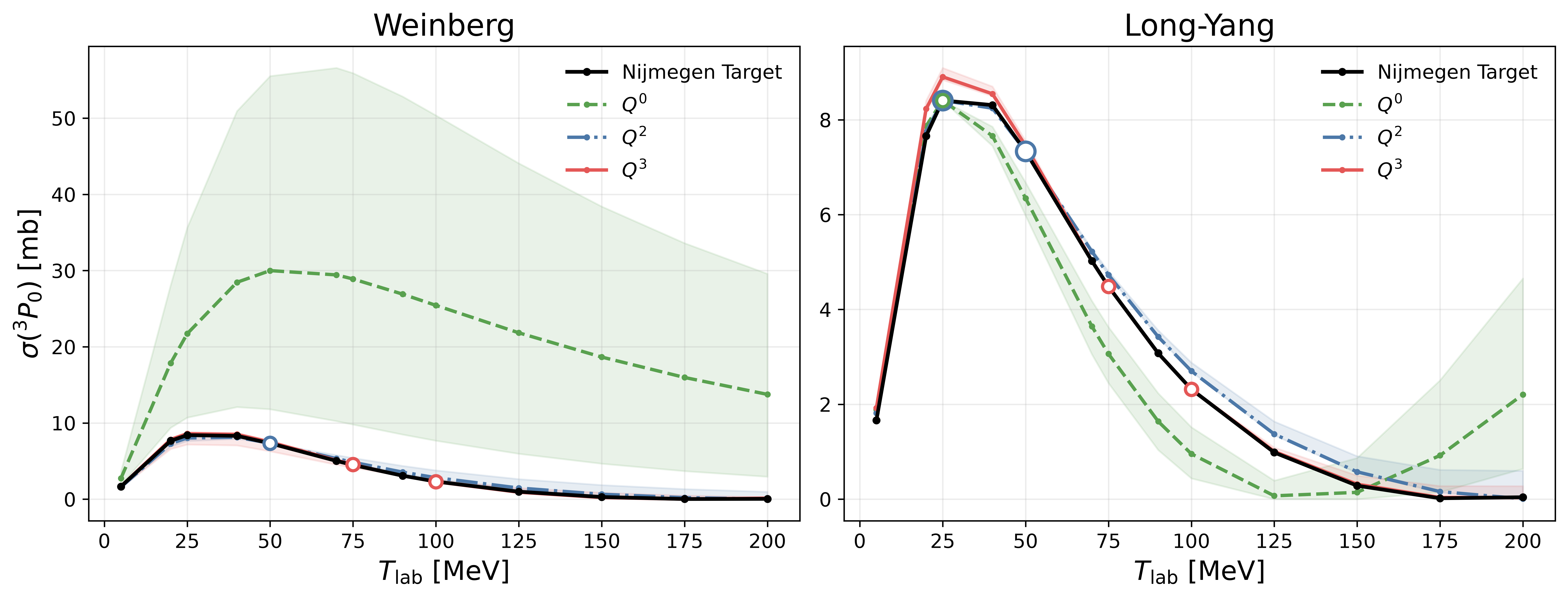}
     \caption{Cross sections calculated using the Weinberg and Long-Yang power counting schemes at various lab energies. Cross sections calculated at final orders $Q^0$, $Q^2$, and $Q^3$ are shown. Open circles represent the lab energies that were selected for fitting LECs to the Nijmegen-1 phase shifts. Plotted cross sections are the median values over the cutoff range 400-800 MeV. Shading indicates the full range of calculated cross sections across cutoffs between 400 and 800 MeV.}
     \label{fig:crosssections}
\end{figure*}

\section{Results and Discussion}
\begin{figure*}[t]
     \includegraphics[scale=0.49]{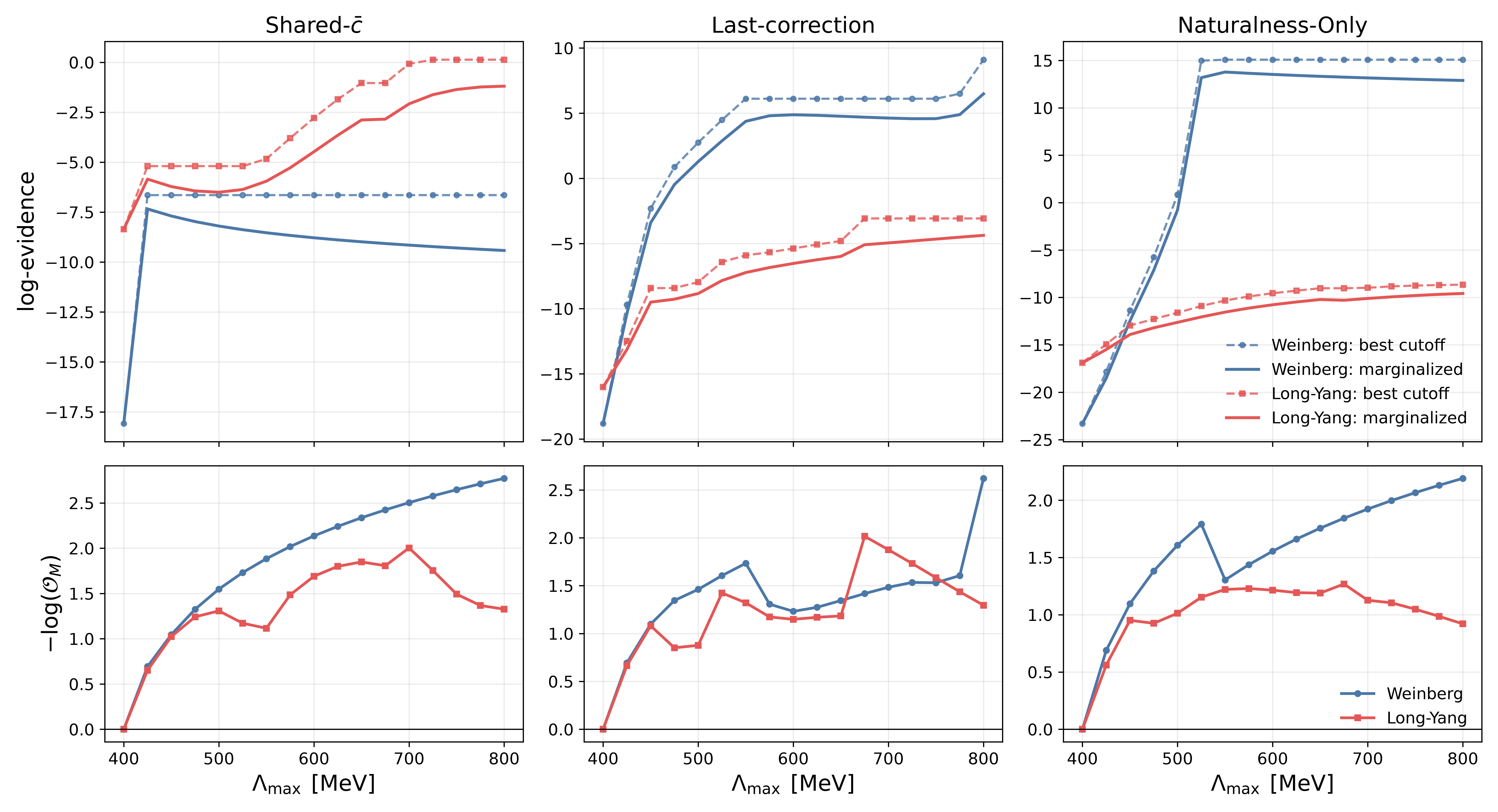}
     \caption{Positive-valued log-Occam penalties $-\log(O_M)$, which quantify the difference between log-best evidence and log-marginalized evidence, resulting from cutoff marginalization for the Weinberg and Long-Yang power counting schemes. The log-best evidence and the log-marginalized evidence, calculated using the set of lab energies $T_{\rm{lab}} = \{ 5, 20, 40, 70, 90, 125, 150, 175, 200 \}$ MeV, are shown for each power counting scheme. Positive-valued log-Occam penalties calculated using the shared-$\bar{c}$, last-correction, and naturalness-only methods for assigning a prior to $\bar{c}$ are shown.}
     \label{fig:occampenalties}
\end{figure*}

The results of the calculations performed in this work are shown in Figs.~\ref{fig:bayesfactor},~\ref{fig:crosssections}, and~\ref{fig:occampenalties}, displaying respectively the log-Bayes factors, model cross sections at final orders $Q^0$ through $Q^3$, and the quantified log-Occam penalties that manifest through cutoff marginalization. To see the effects of somewhat-large lab energies on the analysis, log-Bayes factors for the four sets of lab energies mentioned in Section~\ref{sec:phase-shifts} are shown in Fig.~\ref{fig:bayesfactor}. As the Bayes factors, model cross sections, and Occam penalties are related to one another, each plot provides useful information about the other two, providing insight into the performance across cutoffs, order-by-order naturalness of cross section predictions, and the evidence penalties suffered from each choice of prior distribution.

To understand the log-Bayes factors in Fig.~\ref{fig:bayesfactor}, the predicted cross sections in Fig.~\ref{fig:crosssections} should first be examined. It is seen in Fig.~\ref{fig:crosssections} that at $\mathcal{O}(Q^0)$, the LYC median cross sections are in better agreement with the Nijmegen-1 cross sections, relative to the WC median cross sections, across most lab energies. On the other hand, at final orders $Q^2$ and $Q^3$, it is the WC median cross sections that are seen to have better agreement. As well, at $\mathcal{O}(Q^0)$, the spread of cross sections across cutoffs is far wider for the WC than the LYC; once more, this changes at final orders $Q^2$ and $Q^3$, so that the spread of values is more comparable between the power counting schemes. At least at $\mathcal{O}(Q^0)$ then, the desire to constrain cutoff dependence through the LYC is manifest in the corresponding calculated cross sections.

In line with the above observations, the WC's leading naturalness coefficients $c_2\left( T_{\rm{lab}} \right)$ are found to be of an unnatural size across lab energies. On the other hand, the coefficients $c_3(T_{\rm{lab}})$ are found to be more natural. Thus, between the shared-$\bar{c}$ and last-correction approaches, it is expected that the shared-$\bar{c}$ approach will have a greater relative favor towards the LYC. Indeed, that is seen to be the case in Fig.~\ref{fig:bayesfactor}, where across most cutoff windows, using the shared-$\bar{c}$ approach acts to move the log-Bayes factor towards support for LYC, relative to the corresponding last-correction result. Thus, serving its purpose, the shared-$\bar{c}$ approach explicitly punishes the WC for that lack of order-by-order naturalness by weakening its evidence. 

Interestingly, for each set of lab energies, all three of the approaches used to assign a prior to $\bar{c}$ yield log-Bayes factor plots, Fig.~\ref{fig:bayesfactor}, with a characteristic 'dip' towards favor for the WC around cutoff windows with maximum values of 425 to 550 MeV. That curiosity is chalked up to the fact that the WC is found to have a particularly strong performance around those individual cutoff values. However, its performance flatlines or gets marginally worse at increasing cutoffs, whereas the LYC performance generally increases with increasing cutoff. Hence, when marginalizing over cutoff windows, the generally strong performance of the WC at low cutoffs creates the dips in Fig.~\ref{fig:bayesfactor}, followed by the observed trends of weakening favor for the WC. The log-Occam penalty plots in Fig.~\ref{fig:occampenalties} reflect that reality. Particularly for the shared-$\bar{c}$ and naturalness-only approaches, the WC's penalties increase more rapidly than the LYC's do, indicating that the WC scheme's best evidences are generally at low cutoffs. 

It is noted as well that the plots in Figs.~\ref{fig:bayesfactor} and \ref{fig:occampenalties} have some apparent discontinuities: the naturalness-only subplot of Fig.~\ref{fig:bayesfactor} has an apparent discontinuity at 525 MeV, while Fig.~\ref{fig:occampenalties} has apparent discontinuities going from one cutoff window to another. On the face of it, just by virtue of using a finite grid, apparent discontinuities are not unexpected and using smaller increments for the cutoff windows may smooth over those discontinuities--- however, the plots do not contain true discontinuities anyway. In the naturalness-only subplot of Fig.~\ref{fig:bayesfactor}, the apparent discontinuity is just a reflection of the fact that the model evidence at each cutoff is not of uniform size and thus, as the cutoff window grows with the addition of more cutoff values, the total evidence in favor of a model can suddenly change considerably, with that effect being particularly pronounced for smaller cutoff windows. The same effect applies to Fig.~\ref{fig:occampenalties}, causing the log-Occam penalties to change abruptly. 

As mentioned earlier, another point to address in Fig.~\ref{fig:bayesfactor} is the use of multiple sets of lab energies and the impact of increasingly large lab energies on the model evidence. For the shared-$\bar{c}$ and last-correction approaches, it is seen in Fig.~\ref{fig:bayesfactor} that successive inclusion of $T_{\rm{lab}} = 150, 175, 200$ MeV produces relative favor for the LYC. Notably, the difference made by inclusion of the 175 MeV point is the most impactful, while subsequent inclusion of the 200 MeV lab energy has a comparatively muted effect. As noted in Section~\ref{sec:convergence_informed}, the number of lab energy points used to calculate the convergence-informed model evidence does not need to be the same as used to inform the distribution of $\bar{c}$. We thus examined the effect of high energy lab points by calculating the $\bar{c}$ distribution with low energies only, but including high energies into the model evidence calculations, and vice versa. In the process, we found that whether or not we informed $\bar{c}$ with high lab energies was a significant driver of which model was overall favored. The zero of the ${}^3P_0$ phase shift may also be playing a role.
Near the zero, the final-order cross section that sets the reference
scale in Eq.~\eqref{eq:sigmaref} can be small even when the correction
from one order to the next is appreciable. That correction can therefore
correspond to a large dimensionless coefficient. Through the shared
standard deviation $\bar c$, it can affect the predictive uncertainties at energies
well below the zero.

In light of the fact that the largest set of lab energies used in this work contained nine lab energies, it may seem at first that there would be benefit in using a greater number of lab energies. In principle, one could arbitrarily increase model evidence by doing so. In turn, if one model is favored under our metrics, adding more lab energies to the analysis would make that preference more apparent.  However, that is only the case under the assumption that EFT predictions at each lab energy are uncorrelated. Ultimately, within one or the other EFT, predictions are drawn from the same potential, using contacts fitted to the same data set, using the same reference scale assumptions, etc. Using many energy points thereby risks introducing significant correlations. In contrast, using too few runs the risk of missing important localized features. In turn, in this work, we have used a modest number of lab energy points that are not narrowly spaced. We thus assert that we get the best of both worlds, avoiding correlations between energies as best as we can while not using so few points that we run the risk of missing localized features. We do not however explicitly quantify correlation errors.

\section{Summary}
In this work we used Bayesian model selection methods to perform a new comparison of the Weinberg and Long-Yang chiral power counting schemes with the aim of providing new insights into the long-unsettled debate around the necessity for strict cutoff independence in chiral power counting schemes. In this comparison, we narrowed the analysis to the uncoupled neutron-proton ${}^3P_0$ scattering channel, in which the attractive singular one-pion exchange potential causes the power counting schemes to prescribe the available contact interactions to different orders. The corresponding cross sections calculated up to $\mathcal{O}(Q^3)$ were used as the relevant observables for comparison. Rather than rely solely on the metric of a power counting scheme's ability to match measured quantities, both the predictive power and naturalness of convergence of EFT observables were used as metrics in producing model evidence that quantifies support for each power counting. 

As Bayesian statistics allows for the choice of priors at the discretion of the user, we allowed the model evidence for each power counting to follow Gaussian distributions. The means of the distributions were taken to be the cross sections produced from Nijmegen-1 phase shifts, thus carrying the role of measuring the power counting's predictive power. To facilitate measuring the naturalness of convergence, a generalized formulation of EFT observables in the framing of the BUQEYE collaboration was utilized. In that way, the generalized EFT truncation errors were taken as the distributions' standard deviations. As those truncation errors come with an unknown size parameter $\bar{c} \sim \mathcal{O}(1)$, a selection of three priors on that parameter were considered in this analysis. Two of those priors were determined through a convergence-informed approach, using the convergence history up to final order to inform the priors; the third prior was taken as a standard normal distribution and used as a baseline. 

In this analysis, we did not take a hard stance on cutoff-independence; instead, we marginalized results over a range of cutoff windows with uniform weightings, starting with a lone cutoff $\Lambda = 400$ MeV and incrementing in units of 25 MeV up to a final window with cutoffs between 400 and 800 MeV. Thereby, while not directly addressing the topic of cutoff dependence, we do probe cutoffs beyond the chiral EFT breakdown scale. Likewise, multiple sets of lab energies were considered, with increasing maximum energies, thus probing the effects of high lab energies on the quantified model evidence. 

Across the model evidence calculated in this work and with a set of assumptions about the shared scale $\bar{c}$, it was found that the Weinberg power counting scheme was almost universally preferred; the exceptions being under one prior for $\bar{c}$ when high lab energies are included. Generally, the Weinberg power counting was found to have its strongest performance at lower cutoffs, with only minor improvement thereafter; comparatively, the Long-Yang power counting was seen to generally improve its results with increasing cutoffs. That behavior is believed to be in part reflective of the way that the two power counting schemes handle the high-energy zero of the ${}^3 P_0$ phase shift. Ultimately, marginalizing over cutoff windows, the Weinberg power counting more often produced stronger model evidence under our metrics of comparison. 

This work is a first step toward a systematic Bayesian comparison of EFT power counting schemes. Our analysis can, of course, not by itself settle which renormalization requirements should guide the construction of a power counting. However, it can distinguish proposals by how accurately they predict observables not used in the fit and by how well their order-by-order corrections describe the size of the remaining error. This shifts the emphasis from cutoff dependence alone to what an order-by-order EFT calculation should deliver: accurate predictions with uncertainties that reflect the terms omitted.
The next task is to perform a comprehensive analysis of nucleon–nucleon scattering across many partial waves. A Bayesian fit to scattering data in the spirit of the BUQEYE collaboration would yield joint posterior distributions for the low-energy constants. Propagating those posteriors into predictions for observables not used
in the fit would allow the comparison to account for uncertainty in the fitted interactions as well as EFT truncation uncertainty.

\begin{acknowledgments}
This work was supported by the US Department of Energy under
Contract Nos.\ DE-AC05-00OR22725 and by the National Science Foundation (Grant No.~PHY-2412612).
LP thanks the Institute for Nuclear Theory at the
University of Washington for its kind hospitality and support
during the program “Nuclear Hamiltonians for Advancing Nuclear Physics and Beyond (26-1),” during which this project
was initiated.

We acknowledge the use of artificial intelligence tools in producing the relevant code for this work. All outputs from those tools, including both the code and its computed results, were reviewed for accuracy by the authors. 
\end{acknowledgments}

\begin{appendix}

\section{Phase Shifts at Various Calibration Energies}\label{sec:phase-shift-appendix}
\begin{figure*}
     \includegraphics[scale=0.53]{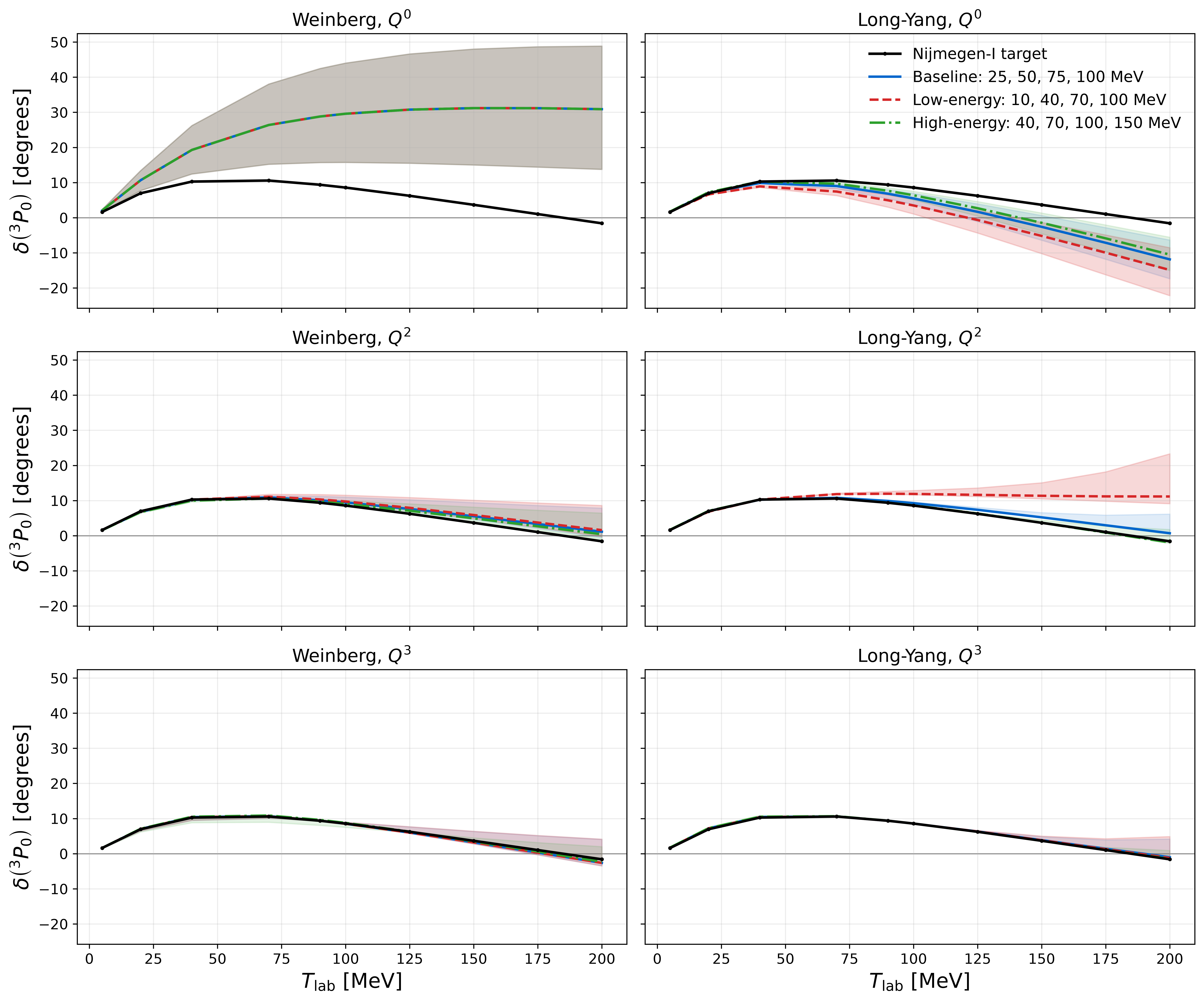}
     \caption{Weinberg and Long-Yang phase shifts at final orders $Q^0$, $Q^2$, and $Q^3$. Plotted phase shifts were calculated at the lab energies $T_{\rm{lab}} = \{ 5, 20, 40, 70, 90, 100, 125, 150, 175, 200 \}$ MeV using LECs fitted from the three sets of calibration energies shown in the legend. Nijmegen-1 phase shifts are plotted for comparison. Plotted phase shifts are the median values over the cutoff range 400-800 MeV. Shading indicates the full range of phase shifts calculated within the cutoff window. }
     \label{fig:phaseshifts}
\end{figure*}
In Section~\ref{sec:phase-shifts}, the choice was made to utilize the calibration energies $T_{\rm{lab}} \in \{25, 50, 75, 100\}$ MeV for the fitting of the LECs and calculation of the model phase shifts. As mentioned, there is nothing that mandates that specific selection of energies, and so here we will present two alternative selections and the resultant phase shifts. In particular, the alternative sets of calibration energies $T^{\rm{low}}_{\rm{lab}} \in \{ 10, 40, 70, 100\}$ MeV and $T_{\rm{lab}}^{\rm{high}} \in \{40, 70, 100, 150\}$ MeV are used. 

The phase shifts resulting from those alternative choices are plotted in Fig.~\ref{fig:phaseshifts}, alongside the baseline $T_{\rm{lab}}^{\rm{base}} \in \{ 25, 50, 75, 100\}$ MeV calculated phase shifts. It is seen that at final order $Q^3$, the deviation from the baseline results is only minor for both power counting schemes. Comparatively, there is more significant deviation at lower orders. At final orders $Q^0$ and $Q^2$, the Long-Yang phase shifts are seen to be closer to the Nijmegen phase shifts when using $T_{\rm{lab}}^{\rm{high}}$, but worse for $T_{\rm{lab}}^{\rm{low}}$. Conversely, for the Weinberg power counting, the three sets of calibration energies perform similarly at final orders $Q^0$ and $Q^2$. 

It is thus seen that while there is minor dependence on the chosen calibration energies, that dependence does not strongly impact the results of this analysis at $\mathcal{O}(Q^3)$. As a final point, it is also found that increasing the size of number of grid points in the numerical calculation of the phase shifts does not have a significant impact on the phase shifts. 

\end{appendix}

\pagebreak

\end{document}